\documentclass[11pt]{article}

\usepackage[margin=0.8in]{geometry}

\usepackage[utf8]{inputenc}
\usepackage[T1]{fontenc}
\usepackage{lmodern}
\usepackage{microtype}

\usepackage{authblk}

\usepackage{amsmath}
\usepackage{amsfonts}
\usepackage{amssymb}
\usepackage{amsthm}
\usepackage{nicefrac}

\usepackage{graphicx}
\usepackage{booktabs}
\usepackage{adjustbox}
\usepackage{makecell}
\usepackage{multirow}

\usepackage{xcolor}
\usepackage{url}
\usepackage{comment}
\usepackage[normalem]{ulem}

\usepackage[hidelinks]{hyperref}
\usepackage[nameinlink]{cleveref}

\newtheorem{theorem}{Theorem}[section]

\newtheorem{lemma}[theorem]{Lemma}

\newcommand{\ex}[1]{\mathbb{E}\left[#1\right]}

\title{Predicting Price Surges with Neural ODE}

\author[1]{Jinu Jeong$^{*}$}
\author[2]{Wonwoo Kang$^{*}$}
\author[3]{Seongyoon Kim$^{*,\dagger}$}
\author[4]{Sungwoo Nam$^{*}$}
\author[5]{Jungsoo Park$^{*}$}

\affil[1]{%
  Indendent Researcher
  \texttt{jinu.j0912us@gmail.com}
}

\affil[2]{%
  International Center for Mathematical Sciences\\
  Institute of Mathematics and Informatics, Bulgarian Academy of Sciences,\\
  Acad. G. Bonchev Str., Bl. 8, Sofia 1113, Bulgaria\\
  \texttt{wonk@math.bas.bg}
}

\affil[3]{%
  Department of Mathematics\\
  University of Illinois at Urbana-Champaign\\
  Urbana, IL 61801, USA\\
  \texttt{sk61@illinois.edu}
}

\affil[4]{%
  Indendent Researcher\\
  \texttt{screaminus@gmail.com}
}

\affil[5]{%
  Indendent Researcher\\
  \texttt{benniepie95@gmail.com}
}

\date{}

\begin{document}

\maketitle
\begingroup
\renewcommand{\thefootnote}{\fnsymbol{footnote}}
\footnotetext[1]{Equal contribution.}
\footnotetext[2]{Corresponding author: \texttt{sk61@illinois.edu}}
\endgroup

\begin{abstract}
Predicting abrupt price surges in financial time series is challenging due to low signal-to-noise ratios and complex temporal dependencies. This paper formulates surge prediction as a binary classification problem and adapts a neural ordinary differential equation (NODE) framework, originally developed for continuous-path reconstruction, to a classification setting. The implicit regularization of NODE, together with this objective shift, contributes to improved predictive performance by mitigating overfitting in noisy financial data. As benchmarks, alongside traditional machine learning models such as LSTM, CNN, and Transformer, a jump-diffusion process with correlated jump components is introduced. The proposed jump-diffusion process incorporates dependencies among jumps by allowing for a shared systematic component, which relaxes the assumption that jumps are independent and identically distributed. Empirical results on Korean and U.S. equity markets show that the NODE-based approach consistently outperforms the benchmark models. These results demonstrate the effectiveness of classification-oriented NODE formulations in predicting abrupt price surges.
\end{abstract}

\section{Introduction}
Learning predictive signals from noisy time series is a challenging problem in machine learning, particularly in domains where the signal-to-noise ratio (SNR) is low and rare events, though infrequent, have a large impact on decision-making. Financial markets provide a natural example of this setting, abrupt price movements such as sharp rises or crashes are economically significant, yet difficult to predict due to weak signal.

A common approach in machine learning is to frame such problems as supervised learning tasks using sequence models, including long short-term memory (LSTM) networks, convolutional neural networks (CNNs), and Transformer architectures. While these models are capable of capturing complex dependencies, they are prone to overfitting in low SNR regimes. Empirical and theoretical studies have shown that highly expressive models can memorize spurious fluctuations in the data rather than extract robust predictive features \cite{Arpit2017Memorization, Zhang2017Rethinking}. This issue is particularly pronounced in financial time series, where noise dominates short-term dynamics \cite{LopezdePrado2018AFML, Gu2020EmpiricalAP, Israel2020CanML}.

These challenges motivate models with inductive biases that restrict the hypothesis space, reducing noise fitting while preserving a relevant temporal structure. Continuous-time models, particularly neural ordinary differential equations (NODE), offer a promising direction. Rather than specifying transformations explicitly, NODE defines latent dynamics through a neural differential equation, inducing a continuous-time mapping governed by a learned vector field. Recent work shows that such models admit Lipschitz-based generalization bounds \cite{Marion2023GenBounds} and exhibit implicit regularization effects under gradient-based training \cite{Marion2024ImplicitReg}, which can mitigate overfitting in noisy environments.

Motivated by these regularization properties, this paper investigates whether a NODE framework can improve the prediction of abrupt price surges in noisy financial time series. The problem is formulated as a binary classification task, and we adapt NODE to this setting through a modified objective: instead of training the model to reconstruct trajectories, it is optimized directly for classification. This change in objective removes unnecessary degrees of freedom associated with path reconstruction, and, together with the implicit regularization of NODE, leads to improved predictive performance in low SNR settings.

The performance of NODE is compared with baseline neural network models, as well as with classical approaches based on stochastic differential equations (SDEs). To provide a strong stochastic benchmark, a generalized jump-diffusion (GJD) process incorporating correlated jumps is introduced. Unlike standard jump-diffusion (JD) model, which assumes independent jumps, this formulation relaxes the assumption by introducing a shared systematic component, providing more realistic modeling of price dynamics in extreme events.

We evaluate our approach on the KOSDAQ (Korea Securities Dealers Automated Quotations) dataset—a trading board of the Korea Exchange in South Korea. This dataset serves as a representative example of a noisy financial time series characterized by frequent extreme movements. For generalizability, the model is also evaluated on the iShares Russell 2000 ETF (IWM), a U.S. small-cap equity market. 

The proposed NODE consistently outperforms both standard deep learning baselines and SDE-based models in the experiments. Additional simulations further support the contributions of its two complementary features: structural regularization, which reduces overfitting in noisy data, and a classification-oriented objective, which improves predictive performance. Among the SDE-based models GJD achieves the strongest performance, however, its fixed parametric structure limits its predictive capability relative to neural network models. 

The remainder of this paper is organized as follows. Section \ref{sec:rel_work} reviews related work in machine learning and stochastic modeling for time series prediction. Section \ref{sec:ML} introduces the NODE framework and benchmark models, including the proposed GJD. Section \ref{sec:case} presents empirical results on the KOSDAQ and IWM datasets and discusses their implications. Section \ref{sec:discussion} concludes with a discussion and directions for future research.

\section{Literature}\label{sec:rel_work}

A key challenge in learning from financial time series is extracting predictive structure under low SNR regimes, where short-term dynamics is dominated by noise and spurious correlations in financial markets \cite{LopezdePrado2018AFML, Gu2020EmpiricalAP, Israel2020CanML}. Sequence models, including LSTM networks, CNNs, and Transformer-based architectures, have demonstrated strong empirical performance across a variety of forecasting tasks \cite{lim2021temporal, livieris2020cnn, Zeng2023CNNTransformer}. However, their high expressive capacity makes them prone to memorizing noise rather than learning generalizable predictive signals \cite{Arpit2017Memorization, Zhang2017Rethinking}. Previous work has attempted to mitigate this issue using explicit regularization techniques, such as dropout, weight decay, early stopping, or denoising preprocessing \cite{Gu2020EmpiricalAP}, which prevent overfitting but do not fundamentally constrain the model class.

An alternative approach is to impose structural constraints on the hypothesis space through continuous-time formulations. NODEs parameterize transformations as the solution of a differential equation, inducing smooth and stable dynamics \cite{Chen2018NODE}. Unlike discrete-layer architectures such as ResNets, which compose independent transformations, NODEs evolve representations along a continuous vector field whose solutions are unique under mild conditions (e.g., by the Picard--Lindel\"{o}f theorem \cite{Coddington1955ODE}) and therefore do not intersect \cite{Dupont2019ANODE}. This structural property restricts the class of representable functions \cite{Zhang2020Approx} and yields implicit regularization with improved generalization behavior \cite{Marion2023GenBounds, Marion2024ImplicitReg}. Recent works have explored NODE-based approaches in financial modeling, primarily focusing on trajectory reconstruction of asset price dynamics \cite{Gao2022NRODE, Issa, JiaBenson, Nguyen2024NODE}. However, several studies suggest that for noisy financial data, directly optimizing predictive objectives such as classification can outperform trajectory-level modeling \cite{Fischer2018LSTM, Leung2000Classification, Nabipour2020Binary}.

While the preceding discussion focuses on learning-based approaches, classical stochastic models have provided the primary framework for modeling financial time series. SDEs are used as a framework for modeling asset price dynamics \cite{bruatian2022geometric, Kahssay2025, sinha2024daily, yan2025bayesian}. JD, in particular, have been widely used to model asset price dynamics that include sudden jumps. For JD with double-exponential jump sizes, \cite{kou2003first} derives tractable expressions for first-passage-time (FPT) distributions, which are central to modeling threshold-crossing events such as sudden price surges. Extensions of this framework include hyper-exponential and mixed-exponential jump models \cite{Cai1, Cai2, Chen2013}, as well as formulations that relax the independence assumption on jump sizes \cite{LinMiaoLeeZheng,Wu2020}. FPT-based approaches are widely applied in financial contexts, such as risk management and ruin theory, where the time to cross a threshold is of primary interest \cite{Goffard, katriel2014gambler, LiuLiBao, Gomezdeniz}. However, the threshold-crossing behavior of models with correlated jumps remains less studied in existing studies. This paper addresses this gap by analyzing the FPT distribution of the GJD with correlated jump components.

In summary, existing approaches either rely on flexible but over-parameterized neural network models that are prone to overfitting in noisy regimes, or on structured stochastic models that impose strong parametric assumptions, limiting representational capacity. The NODE framework provides an alternative by leveraging the implicit regularization of continuous-time neural models while employing a task-specific objective tailored to rare-event prediction.

\section{Models}\label{sec:ML}

This section describes the modeling framework used to predict sudden and large stock price movements. The primary model is a NODE-based classifier. It takes a 30-day window of four standardized features—price, volume, Sharpe ratio, and volatility—and predicts the probability of at least a 20\% surge over the subsequent 20 trading days. Benchmark models, introduced later in the section, follow the same supervised classification setting but omit the latent ODE dynamics and consider alternative encoder architectures, including LSTM, CNN, and Transformer. The section also reviews the classical JD setting analyzed in \cite{kou2003first} and introduces GJD that permits serial correlation in jump magnitudes. For benchmarks, full details are deferred to the Appendix.

\subsection{NODE}
\label{sec:NODEmethod}
We adopt a NODE-based framework for binary surge classification, departing from the trajectory modeling paradigm commonly used in prior work. Our architecture consists of three components: an LSTM encoder, a NODE layer, and a classification head. Rather than passing the LSTM features directly to the classifier, we treat them as an initial state and evolve them through a learned continuous-time dynamical system before classification. The NODE thus acts as a latent-space refinement stage, distilling the LSTM representations by suppressing noisy or spurious components while preserving predictive structure. This design is motivated by the low SNR nature of financial data \cite{Gu2020EmpiricalAP, LopezdePrado2018AFML}: even when the prediction target is simplified to a binary label, expressive encoders can still retain spurious patterns in their learned features \cite{Zhang2017Rethinking, Arpit2017Memorization}. NODE counteracts this by constraining the refinement through its implicit structural regularization. By the Picard--Lindel\"{o}f theorem, solutions to the underlying dynamical system are unique, which means that distinct inputs must follow non-intersecting trajectories through the latent space \cite{Dupont2019ANODE}. This restricts the model to smooth, topology-preserving transformations, effectively limiting the class of learnable functions and preventing the network from fitting arbitrary noise patterns \cite{Zhang2020Approx}. These regularization properties have been empirically linked to improved robustness against noise and input perturbations \cite{Yan2019Robustness}, making the NODE refinement stage particularly well-suited for suppressing the spurious features in noisy financial data.

\paragraph{LSTM Encoder}
The encoder maps the input sequence 
\(\mathbf{X} = [\mathbf{x}_1,\ldots,\mathbf{x}_T]^{\top} \in \mathbb{R}^{T\times 4}\), where $T = T_{\mathrm{past}}$ denotes the input sequence length, into a latent initial condition \(\mathbf{z}_0 \in \mathbb{R}^{d_z}\) through a nonlinear transformation. Formally, the encoder is defined as a mapping \(E_\phi : \mathbb{R}^{T\times 4} \to \mathbb{R}^{d_z}\) parameterized by an LSTM network followed by the projection:
\[
\mathbf{h}_t, \mathbf{c}_t = \mathrm{LSTM}_\phi(\mathbf{X}), 
\qquad 
\mathbf{z}_0 = W_e\, \mathbf{h}_{T} + \mathbf{b}_e.
\]
Here, \(\phi\) denotes the parameters of the two-layer LSTM, and \(W_e \in \mathbb{R}^{d_z \times 128},\, \mathbf{b}_e \in \mathbb{R}^{d_z}\) are the weights and bias of the final linear layer, with $d_z = 128$. This nonlinear mapping effectively compresses the observed price sequence into a latent initial condition, providing the starting point for subsequent continuous-time ODE dynamics.

\paragraph{Latent ODE dynamics}
Given the latent initial condition \(\mathbf{z}_0\),  
the latent trajectory \(\mathbf{z}(t)\) evolves in continuous time according to a NODE:
\[
\frac{d\mathbf{z}(t)}{dt} = f_\theta(\mathbf{z}(t)), 
\qquad 
\mathbf{z}(0) = \mathbf{z}_0.
\]
The dynamics function \(f_\theta : \mathbb{R}^{d_z} \to \mathbb{R}^{d_z}\)  
defines a learnable vector field parameterized by a fully connected neural network:
\[
f_\theta(\mathbf{z}) = \alpha \, g_\theta(\mathbf{z}), 
\qquad 
g_\theta(\mathbf{z}) 
= W_3\, \sigma\!\Big(\mathrm{LN}\!\big(W_2\, \sigma(\mathrm{LN}(W_1 \mathbf{z} + \mathbf{b}_1)) + \mathbf{b}_2\big)\Big) + \mathbf{b}_3,
\]
where \(\sigma(\cdot)\) denotes the SiLU activation, $\mathrm{LN}(\cdot)$ denotes the normalization of the layer applied after each hidden linear transformation, and \(\alpha\) is a learnable scalar controlling the scale of the vector field. Continuous-time evolution is numerically integrated from $t=0$ to $t=1$ using an adaptive ODE solver (Dormand--Prince method) with the adjoint sensitivity technique \cite{Chen2018NODE}:
\[
\mathbf{z}(1) = \mathrm{ODESolve}\!\left(f_\theta, \mathbf{z}_0, [0, 1]\right).
\]
The terminal latent state $\mathbf{z}(1)$ summarizes the continuous-time evolution of the encoded sequence and is passed to the classification head.

\paragraph{Classification Head}
The terminal latent state $\mathbf{z}(1)$ is passed through a two-layer feed-forward classification head $C_\psi : \mathbb{R}^{d_z} \to \mathbb{R}^{2}$:
\[
C_\psi(\mathbf{z}(1)) = W_\psi^{(2)}\, \sigma\!\big(W_\psi^{(1)} \mathbf{z}(1) + \mathbf{b}_\psi^{(1)}\big) + \mathbf{b}_\psi^{(2)},
\]
where $\sigma(\cdot)$ denotes the SiLU activation. The surge probability is obtained via
\[
p = \mathrm{softmax}\!\big(C_\psi(\mathbf{z}(1))\big)_1,
\]
and the binary prediction is given by $\hat{y} = \mathbf{1}[p \geq 0.5]$. The model parameters $(\phi, \theta, \psi)$ are jointly optimized by minimizing the cross-entropy loss with $L_1$ regularization:
\[
\mathcal{L} = \mathcal{L}_{\mathrm{CE}} + \lambda \sum_{i} |\theta_i|,
\]
where $\lambda = 10^{-5}$, consistent with the baseline models.

\paragraph{Training and evaluation}
As described above, the parameters $(\phi, \theta, \psi)$ are jointly optimized by minimizing the binary cross-entropy. Gradients through the ODE solver are computed using the adjoint-state method \cite{Chen2018NODE}, which enables memory-efficient backpropagation through the continuous-time dynamics without storing intermediate solver states. During the evaluation, the binary prediction is inferred from the predicted surge probability $p = \mathrm{softmax}(C_\psi(\mathbf{z}(1)))_1$ using the threshold \(0.5\), {\it i.e.}, $\hat{y} = \mathbf{1}[p \geq 0.5]$. Detailed evaluation metrics for the experiments are described in Section \ref{subsec:setup}.

\paragraph{Supplementary strategy: trajectory reproduction}

To distinguish the contribution of the classification-oriented objective from that of the NODE architecture itself, a trajectory-reproducing NODE variant (NODE-T) is constructed as a controlled comparison. NODE-T shares the same architecture with NODE but is trained to reconstruct future price trajectories rather than directly classify surges. The classifier's encoder and ODE are reused, but the head is replaced by a decoder $\mathbb{R}^{128}\!\to\!\mathbb{R}^{4}$, predicting all four feature channels at integer steps from $t=0$ to $t=H-1$, where $H$ is a look-ahead horizon.
Training uses a channel-weighted mean squared error loss, where the price channel is assigned three times the weight of the other feature channels, together with the same \(L_1\) regularization term. At inference, the predicted log-returns are accumulated and exponentiated into a price trajectory, and the maximum return becomes the decision score. A sample is classified as a surge when this score reaches $20\%$, which is used for the evaluation.

\subsection{Benchmark Machine Learning Models}
\label{sec:direct_prediction}

We compare our NODE model against three direct prediction baselines that map input sequences to binary surge labels. The primary baseline is an LSTM model that uses the same encoder and classification head as the NODE architecture (Section~\ref{sec:NODEmethod}), but connects them directly without the intermediate ODE layer. This setup isolates the contribution of the NODE refinement stage, as the only architectural difference between the two models is the presence of the ODE dynamics. We additionally include CNN and Transformer baselines that retain the same classification head but replace the LSTM encoder with convolutional and self-attention encoders, respectively. These models encode different inductive biases over temporal structures: CNNs are suited for short-term local patterns, LSTMs for sequential dependencies, and Transformers for flexibly combining information across varying time scales. Detailed architectural configurations are provided in the Appendix~\ref{app:model_architectures}.

\subsection{Generalized Jump Diffusion Process}\label{sec:SDE}

JD, which is a subclass of L\'{e}vy processes, is widely used in financial modeling to describe asset price dynamics \cite{EJP03,kou2002jump,Merton76}. To analyze abrupt price changes, \cite{kou2003first} studies the FPT problem for flat boundaries under the assumption that the jump sizes are independent and identically distributed (i.i.d.). In practice, however, abrupt price movements are frequently driven by systemic events such as shared information shocks or earnings announcements. Given these factors, the assumption of independent jump sizes is often unrealistic. Empirically, jumps occurring within short time windows, for example over several consecutive days, exhibit non-negligible dependence \cite{Lewis01,LLT10,Wu2022AJP}. Motivated by these observations, this paper proposes a GJD framework that explicitly accounts for such dependence and studies its FPT distribution.

To formalize this setting, let \( (\Omega, \mathcal{F}, (\mathcal{F}_t)_{t \geq 0}, \mathbb{P}) \) be a filtered probability space modeled by a strong Markov process \( X = \{X_t, t \geq 0\} \), together with a family of probability measures \( \{\mathbb{P}^x, x \geq 0\} \), where \( \mathbb{P}^x(X_0 = x) = 1 \). The first passage time $\tau_b$ is then defined as $\tau_b := \inf\{t \geq 0 : X_t \geq b\}$ where \(X_{\tau_b}:=\lim\sup_{t\rightarrow \infty}X_t\) on the set \(\{\tau_b=\infty\}\) and $b>0$. The JD in \cite{kou2003first} (see also \cite{Belkaid2017, FS13, kou2002jump}) considers the process given by
\begin{equation}
X_t = \mu t + \sigma W_t + \sum_{i=1}^{N_t} Y_i, \quad X_0 \equiv 0,\label{eq:stocha}
\end{equation}
where \( \{W_t\}_{t \geq 0} \) is a standard Brownian motion, \( \{N_t\}_{t \geq 0} \) is a Poisson process with intensity \( \lambda \), and \( \mu \) and \( \sigma > 0 \) represent the drift and volatility of the diffusion part, respectively. The jump sizes \( \{Y_1, Y_2, \dots\} \) are assumed to be i.i.d., and also \( \{W_t\} \), \( \{N_t\} \), and the collection \( \{Y_i\} \) are assumed to be mutually independent.

We generalize classical JD by introducing a correlation structure among the jump sizes via a shared systemic component. Specifically, we consider a total jump process of the form
\[
\sum_{i=1}^{N_t} Y_i\quad\text{s.t.}\quad Y_i = Z + \epsilon_i,\,\,\,\,\forall i
\]
where \( N_t \) is a Poisson process with rate \( \lambda \), and \( Z \sim p X_1 + q X_2 \), where \( X_1 \sim \text{Exp}(\lambda_1) \) and \( X_2 \sim \text{Exp}(\lambda_1') \). Here, \( p \) and \( q \) are mixing coefficients satisfying \( |p| + |q| = 1 \), where \( p > 0 \) corresponds to the positive jump component \( X_1 \), and \( q < 0 \) corresponds to the negative jump component \( X_2 \). The random variable \( Z \) represents a common, systemic component shared across all jumps, which introduces correlation between them. This provides a natural generalization, as jumps are often followed by additional movements in the same direction, reflecting momentum driven by a common underlying cause. Then, the effect of the same shock would change as time goes which is accounted for by the idiosyncratic components \( \epsilon_i \sim \text{Exp}(\lambda_2) \), which are independent across \( i \), and are also independent of \( Z \).

Note that, given a fixed number of jumps \( N_t = n \), the total jump size becomes
\[
\sum_{i=1}^n Y_i = nZ + \sum_{i=1}^n \epsilon_i.
\]
Under this model, the distribution of \( nZ \) is a mixture of exponentials scaled by \( n \), $nZ \sim p\,\text{Exp}(\lambda_1 / n) + q\,\text{Exp}(\lambda_1' / n).$ Also note that the sum \( \sum_{i=1}^n \epsilon_i \) follows a Gamma distribution $\sum_{i=1}^n \epsilon_i \sim \text{Gamma}(n, \lambda_2).$ With Taylor expansion which effectively linearizes the impact of correlated jumps, we may write the moment generating function of $X_t$ as $\mathbb{E}[e^{\theta X_t}] = e^{G(\theta)t}$ (see Lemma \ref{lem:MGF_X_t_approx}). This approximation enables us to derive a closed-form expression for the Laplace transform of FPT, which is both computationally efficient and structurally analogous to classical results in \cite{kou2003first}. The lemmas and proofs for Theorem \ref{thm:laplace} are deferred to Appendix \ref{app:proof_SDE}. 
\begin{theorem}\label{thm:laplace}
For any $\alpha>0,$ let two distinct positive roots of $G(\theta)=\alpha$ as $\beta_1$ and $\beta_2$. Then, we have the following Laplace transform.
\begin{align}
\ex{e^{-\alpha \tau_b}}=\frac{\lambda_1-\beta_1}{\lambda_1}\frac{\beta_2}{\beta_2-\beta_1}e^{-b\beta_1}+\frac{\beta_2-\lambda_1}{\lambda_1}\frac{\beta_1}{\beta_2-\beta_1}e^{-b\beta_2}\label{eq:laplace}
\end{align}
\end{theorem}
The numerical simulation for inverting the Laplace transform in \eqref{eq:laplace} and recovering the FPT distribution is presented in Appendix \ref{app:laplace_inv}. This inversion yields the model-implied surge probability used in the empirical experiment in the following section.



\section{Experiments}\label{sec:case}

This section evaluates the proposed NODE model against two families of baselines on the KOSDAQ and IWM datasets: classical stochastic models (JD and our proposed GJD) and standard neural sequence models (LSTM, CNN, Transformer). The comparison is designed to assess whether NODE consistently outperforms both SDEs and the discrete-time deep learning architectures commonly used for financial time series. 

For clarity of presentation, the main analysis focuses on a primary empirical specification, while additional settings and benchmark models are deferred to the appendices. Specifically, this section restricts attention to a fixed look-back window and prediction horizon. Results under alternative look-back windows and prediction horizons, as well as across additional datasets, are provided in Appendices \ref{app:full_results} and \ref{app:add_test}. To assess whether GJD is representative among SDE-based benchmarks, additional stochastic models are also considered. These models are introduced in Appendix~\ref{sec:benchmark}, and the corresponding simulation results are reported in Appendix~\ref{app:add_test}.

\subsection{Experimental Setup}\label{subsec:setup}

\paragraph{Dataset.}
Daily closing prices of firms in the KOSDAQ and IWM indices are used for the empirical analysis. The data span covers 2017–2024 for KOSDAQ and 2021–2026 for IWM. We select KOSDAQ and IWM as our primary datasets because they exhibit significantly higher volatility compared to stable markets such as S\&P 500 (Figure \ref{fig:rolling_variance} in Appendix \ref{app:add_test}). This high volatility makes KOSDAQ and IWM suitable testbeds for evaluating the effectiveness of NODE under noisy financial data. Note that stocks suspended due to financial instability or regulatory actions are excluded from all datasets. This does not introduce selection bias in our comparative analysis, since all models are evaluated on the same filtered datasets and the removed cases reflect exogenous market constraints rather than model-specific requirements.

We focus on individual equities rather than derivative instruments such as options, as our objective is to predict abrupt price surges driven by underlying market dynamics. Option prices embed additional layers of complexity, such as maturity structure, which can distort the relationship between observed prices and extreme movements. In contrast, individual stock prices provide a more direct signal for studying rare event dynamics and for evaluating the predictive capability of data-driven models.

\paragraph{Labeling and Dataset construction}
Surge prediction is formulated as a binary classification problem, consistent with the classification rule defined above. For each ticker and day $t$, the label is positive if the price increases by at least $20\%$ within the next $H=20$ trading days. A positive prediction is assigned when the predicted probability exceeds $0.5$ based on information from a look-back window of $T_\mathrm{past}=30$ days. Especially for machine learning models, each ticker is partitioned chronologically into training (60\%), validation (10\%), and test (30\%) sets without shuffling, thereby preserving the causal temporal structure of financial time series and preventing look-ahead bias. To reduce computational cost, we randomly subsample 20\% of the training data using a fixed seed, while retaining the full validation and test sets to ensure reliable model evaluation.

\paragraph{Features.} 
The proposed NODE and the neural baselines (LSTM, CNN, and Transformer) all share the same input, $T_\mathrm{past}$-days window of four features: log-price return, log-trading volume change, Sharpe ratio, and volatility. The Sharpe ratio and volatility are standardized via z-scores computed on the training partition only and applied identically to validation and test sets. JD and GJD, in contrast, take only the closing price as an input, derived from the same window $T_\mathrm{past}=30$. 

The neural models use a pooled training approach across all tickers within each market. In contrast, the SDE models employ ticker-specific parameterization; that is, parameters are estimated independently for each ticker, resulting in a unique model for every individual asset.

\paragraph{Mathematical Setup}

To separate price changes into diffusion and jump components, a boundary adjustment (BA) is implemented. Within JD and GJD frameworks, jump events are identified using a BA, specifically, a jump is defined to occur whenever the log-return \(r_t = \ln(S_t / S_{t-1})\) exceeds the threshold \(\mathcal{B} = BA \cdot \sigma\), where $\sigma$ denotes the rolling standard deviation. $BA$ serves as a critical scaling factor; log-returns that do not exceed $\mathcal{B}$ are attributed to the continuous component of the model, whereas those surpassing the threshold are classified as the discrete jump component. This procedure separates significant discontinuities from ordinary market fluctuations, allowing jump events to be identified from raw price data.

\paragraph{Classification performance metric}
Predictive performance is evaluated using precision and recall, with formal definitions provided in Appendix~\ref{app:full_results} for completeness. To provide a robust assessment independent of the specific choice of decision threshold $\gamma$, we also compute the average precision (AP)
\[\text{AP} = \sum_n (R_n - R_{n-1}) P_n\]
where $P_n$ and $R_n$ denote precision and recall at the $n$-th threshold. AP captures the precision--recall tradeoff across thresholds and is well suited for highly imbalanced surge labels. The test set is evaluated only once for final reporting.

\subsection{Result}\label{subsec:result}
Based on the experimental setup, the performance metrics are reported in Table \ref{tab:evaluation_combined}. For the KOSDAQ dataset, the top panel of Table \ref{tab:evaluation_combined} shows that neural network models outperform classical stochastic models, with NODE achieving the strongest performance. In particular, the proposed NODE model achieves the highest AP of 0.1830 among all models, outperforming standard deep learning baselines- Transformer (0.1401), CNN (0.1377), and LSTM (0.1366). While the recall of NODE (0.4361) is comparable to that of Transformer (0.4591), CNN(0.4491), and LSTM (0.4452), NODE attains substantially higher precision (0.1857) than Transformer (0.1352) and LSTM (0.1356), resulting in a superior precision-recall tradeoff. 

Importantly, NODE improves AP by approximately 35\% over LSTM (0.1830 vs.\ 0.1360), which uses the same encoder and classification head but omits the intermediate ODE layer. This improvement is driven primarily by a substantial gain in precision while maintaining comparable recall. To ensure the robustness of these findings, each neural network model is trained across multiple independent trials with different random seeds. The values reported in parentheses represent the standard deviations across these trials. The fact that the variation across trials is small relative to the AP gap between models indicates that the superior performance of NODE is not driven by a particular random initialization.

Among the stochastic benchmarks, GJD achieves the best AP, improving over JD by allowing jumps to share a systematic component. This suggests that relaxing the independent-jump assumption provides a stronger stochastic baseline. However, the improvement remains limited, the best GJD specification achieves an AP of 0.0540, which is substantially below the AP values of all neural network models. This gap indicates that, despite the generalization, fixed parametric SDE-based models remain less effective than neural approaches for capturing predictive patterns in noisy financial time series.

\begin{table}[t]
\centering
\caption{Results on KOSDAQ (2017--2024) and IWM (2021--2026)}
\label{tab:evaluation_combined}
\adjustbox{max width=\linewidth}{%
\begin{tabular}{lccc|lccc}
\toprule\toprule
\multicolumn{8}{c}{\rule{0pt}{2.6ex}\textbf{KOSDAQ}\rule[-1.2ex]{0pt}{0pt}} \\
\midrule
\multicolumn{4}{c|}{\textit{Classical stochastic models}} & \multicolumn{4}{c}{\textit{Neural network models}} \\
\textbf{Model} & \textbf{Pre.} & \textbf{Rec.} & \textbf{AP} & \textbf{Model} & \textbf{Prec.} & \textbf{Rec.} & \textbf{AP} \\
\midrule
JD & & & & LSTM & 0.1374 & 0.4329 & 0.1360 \\
\quad BA$=1.5$ & 0.2475 & 0.1775 & 0.0494 & & $(\pm.0037)$ & $(\pm.0262)$ & $(\pm.0017)$ \\
\quad BA$=2.0$ & 0.2508 & 0.1279 & 0.0360 & CNN & 0.1393 & 0.4549 & 0.1383 \\
\quad BA$=2.5$ & 0.2689 & 0.0471 & 0.0142 & & $(\pm.0011)$ & $(\pm.0199)$ & $(\pm.0014)$ \\
\quad BA$=3.0$ & 0.2833 & 0.0100 & 0.0033 & Transformer & 0.1352 & 0.4591 & 0.1401 \\
GJD & & & & & $(\pm.0004)$ & $(\pm.0078)$ & $(\pm.0006)$ \\
\quad BA$=1.5$ & 0.2188 & 0.2422 & \textbf{0.0540} & NODE & 0.1857 & 0.4361 & \textbf{0.1830} \\
\quad BA$=2.0$ & 0.2477 & 0.0985 & 0.0253 & & $(\pm.0038)$ & $(\pm.0097)$ & $(\pm.0023)$ \\
\quad BA$=2.5$ & 0.2808 & 0.0267 & 0.0079 & NODE-T & 0.2208 & 0.0368 & 0.1584 \\
\quad BA$=3.0$ & 0.2852 & 0.0032 & 0.0009 & & $(\pm.0266)$ & $(\pm.0103)$ & $(\pm.0129)$ \\
\midrule\midrule
\multicolumn{8}{c}{\rule{0pt}{2.6ex}\textbf{IWM}\rule[-1.2ex]{0pt}{0pt}} \\
\midrule
\multicolumn{4}{c|}{\textit{Classical stochastic models}} & \multicolumn{4}{c}{\textit{Neural network models}} \\
\textbf{Model} & \textbf{Pre.} & \textbf{Rec.} & \textbf{AP} & \textbf{Model} & \textbf{Prec.} & \textbf{Rec.} & \textbf{AP} \\
\midrule
JD & & & & LSTM & 0.2032 & 0.5699 & 0.2082 \\
\quad BA$=1.5$ & 0.2532 & 0.2013 & 0.0598 & & $(\pm.0016)$ & $(\pm.0056)$ & $(\pm.0020)$ \\
\quad BA$=2.0$ & 0.2517 & 0.1112 & 0.0333 & CNN & 0.2221 & 0.5941 & 0.2299 \\
\quad BA$=2.5$ & 0.2428 & 0.0199 & 0.0059 & & $(\pm.0035)$ & $(\pm.0191)$ & $(\pm.0033)$ \\
\quad BA$=3.0$ & 0.1989 & 0.0016 & 0.0004 & Transformer & 0.2036 & 0.5804 & 0.2008 \\
GJD & & & & & $(\pm.0016)$ & $(\pm.0046)$ & $(\pm.0049)$ \\
\quad BA$=1.5$ & 0.2183 & 0.2986 & \textbf{0.0683} & NODE & 0.2538 & 0.7336 & \textbf{0.3135} \\
\quad BA$=2.0$ & 0.2478 & 0.0974 & 0.0264 & & $(\pm.0062)$ & $(\pm.0231)$ & $(\pm.0019)$ \\
\quad BA$=2.5$ & 0.2582 & 0.0156 & 0.0044 & NODE-T & 0.3320 & 0.0416 & 0.2373 \\
\quad BA$=3.0$ & 0.2459 & 0.0012 & 0.0003 & & $(\pm.0609)$ & $(\pm.0252)$ & $(\pm.0130)$ \\
\bottomrule\bottomrule
\end{tabular}
}
\end{table}

The contributions of the direct classification objective and implicit regularization are examined separately to clarify the mechanisms underlying NODE’s performance gains. First, to isolate the effect of the classification-oriented objective, NODE is compared with NODE-T. As shown in the top panel of Table \ref{tab:evaluation_combined}, NODE-T achieves an AP of 0.1584, lower than 0.1830 achieved by the proposed NODE. This suggests that the improvement is not solely attributable to the NODE architecture; directly optimizing the classification objective contributes to predictive performance. Note, the relatively large AP standard deviation for NODE-T is expected due to the mismatch between its training objective and the evaluation criterion.

Second, the train--test AP comparison in Table~\ref{tab:train_test_ap_drop_combined} provides evidences for the generalization behavior of NODE. On the KOSDAQ dataset, NODE exhibits a smaller AP difference between train and test performance (0.5097) than LSTM (0.5576). Given their comparable train AP values, this smaller gap indicates that NODE generalizes more effectively from the training data to the test data, suggesting that it learns more robust predictive representations in low SNR regimes. This observation is consistent with the implicit regularization effect induced by continuous-time latent dynamics.

The results for IWM largely confirm the conclusions drawn from the analysis on KOSDAQ while strengthening their generality. On the bottom panel of Table \ref{tab:evaluation_combined}, NODE again achieves the highest AP (0.3135), where the performance gap between NODE and the benchmark models becomes even larger in IWM. This suggests that its advantage is not dataset-specific but robust in different markets. Neural network models also continue to outperform classical stochastic approaches. Among the SDE-based models, GJD with BA = 1.5 achieves the highest AP (0.0683), although its performance remains substantially below that of the neural models.

Note that the performances across all neural models is improved in IWM, particularly in recall, suggesting that extreme events are more detectable. Even though both datasets consist of small-cap equities, IWM exhibits a clearer temporal structure than KOSDAQ, enabling models to capture more true positives. NODE not only maintains its precision advantage over other models, but also significantly improves recall, thereby dominating both dimensions. 

Regarding the effects of individual features, NODE-T achieves an AP of 0.2373, compared with 0.3135 for the proposed NODE, confirming the contribution of the classification-oriented objective. The train--test AP comparison for the IWM dataset in Table~\ref{tab:train_test_ap_drop_combined} provides similar evidence. NODE exhibits a smaller AP drop (0.4268) than LSTM (0.5164), despite having a comparable train AP. This pattern is consistent with the implicit regularization effect observed on the KOSDAQ dataset. Overall, the IWM results reinforce the main conclusion that NODE remains effective in noisy prediction settings, whereas parametric SDE models remain too restrictive.

\begin{table}[t]
\centering
\caption{Train--test AP comparison for LSTM and NODE on KOSDAQ and IWM}
\label{tab:train_test_ap_drop_combined}
\adjustbox{max width=\linewidth}{%
\begin{tabular}{llccc}
\toprule\toprule
\textbf{Dataset} & \textbf{Model} & \textbf{Train AP} & \textbf{Test AP} & \textbf{Difference} \\
\midrule
\multirow{2}{*}{KOSDAQ} 
  & LSTM & 0.6942 $(\pm 0.0042)$ & 0.1366 $(\pm 0.0014)$ & 0.5576 $(\pm 0.0031)$ \\
  & NODE & 0.6936 $(\pm 0.0001)$ & 0.1839 $(\pm 0.0021)$ & 0.5097 $(\pm 0.0021)$ \\
\midrule
\multirow{2}{*}{IWM}
  & LSTM & 0.7238 $(\pm 0.0041)$ & 0.2074 $(\pm 0.0008)$ & 0.5164 $(\pm 0.0039)$ \\
  & NODE & 0.7410 $(\pm 0.0007)$ & 0.3142 $(\pm 0.0018)$ & 0.4268 $(\pm 0.0021)$ \\
\bottomrule\bottomrule
\end{tabular}
}
\end{table}

\section{Discussion}\label{sec:discussion}
This paper investigates surge prediction using a NODE-based framework and compares its performance with benchmark models. The empirical results on low-SNR datasets highlight three main findings. First, the proposed NODE achieves the best performance among all neural and SDE-based models, reflecting the benefits of implicit regularization. Second, the comparison with the NODE-T confirms that the performance gain is not solely due to model capacity, but also to the shift from path reconstruction to direct classification. Third, GJD improves over JD by relaxing the independent-jump assumption through a shared systematic component. However, its performance remains below that of all neural models, suggesting that further generalization may be necessary. 

Improved predictive performance can be societally beneficial by supporting decision-making for both individuals and financial institutions. For example, it enables earlier detection of extreme market movements, contributing to more effective risk management, as well as more efficient portfolio rebalancing. Potential negative impacts are indirect and may arise in applications, including misuse in speculative trading and the amplification of market inefficiencies.

There are several limitations and directions for future work. One limitation of NODE is its computational cost. Since training NODE relies on the adjoint sensitivity method for gradient computation, it requires greater computational effort than benchmark models such as LSTM. This makes the framework less suitable for latency-sensitive applications, although it remains appropriate for lower-frequency settings such as daily trading. 

Empirically, the predictive performance of NODE depends on the underlying market regime. Its advantage over the benchmarks is most pronounced in high-volatility, noisy environments such as KOSDAQ and IWM, while the performance gap narrows, though remains positive, in lower-noise environments such as the S\&P 500 (Appendix~\ref{app:add_test}). 

This regime dependence suggests a promising direction for future research. Although SDE-based models alone exhibit weaker performance than neural network models, combining stochastic dynamics with neural architectures may improve performance in lower-noise settings. In particular, neural stochastic differential equations could offer a useful bridge between the flexible function approximation of neural networks and the continuous-time stochastic structure of classical SDEs. Such an approach may be particularly useful in relatively stable markets such as the S\&P 500, where predictive performance may depend more on capturing small stochastic variations than on filtering noisy movements.

\newpage

\bibliographystyle{plain}
\bibliography{bibliography}


\newpage

\appendix
\section{Machine Learning Architectures}
\label{app:model_architectures}

This appendix provides the full mathematical specifications of the CNN and Transformer 
baseline models introduced in Section~\ref{sec:direct_prediction}. The LSTM baseline 
shares the same encoder architecture as the NODE model described in 
Section~\ref{sec:NODEmethod}, differing only in that the intermediate ODE layer is 
removed and the encoded representation $\mathbf{z}_0$ is passed directly to the 
classification head. Each model defines a parametric mapping
\[
f_{\theta} : \mathbb{R}^{T\times d} \longrightarrow \mathbb{R}^2,
\]
where $T = T_\mathrm{past}$ denotes the input sequence length and \(d=4\) the feature dimension (price log-return, volume log-change, standardized Sharpe ratio, and volatility $z$-score). All models output unnormalized logits in \(\mathbb{R}^2\) corresponding to the binary surge label. Throughout appendix, \(\mathbf{W}\) will represent a weight matrix, \(\mathbf{H}\) will represent a feature representation, and \(\mathbf{b}\) will represent a bias vector.

\subsection{Convolutional Neural Network (CNN)}
The CNN baseline applies a hierarchical one-dimensional convolutional mapping along
the temporal axis. Let the input be \(\mathbf{X} = [\mathbf{x}_1,\ldots,\mathbf{x}_T]^{\top}
\in \mathbb{R}^{T\times d}\). Define a convolutional block with $c_{\mathrm{in}}$ input
channels, $c_{\mathrm{out}}$ output channels, and kernel size $k=3$ as
\[
\mathrm{ConvBlock}_{c_{\mathrm{in}},\,c_{\mathrm{out}}}(\mathbf{H})
= \phi\!\left(\mathrm{BN}\!\left(
  \mathrm{Conv1D}_{k=3}^{c_{\mathrm{in}}\to c_{\mathrm{out}}}(\mathbf{H})
  \right)\right),
\]
where $\phi(\cdot)$ denotes the GELU activation and $\mathrm{BN}(\cdot)$ denotes batch
normalization. The complete forward pass is given by
\[
\begin{aligned}
\mathbf{H}_1 &= \mathrm{MaxPool}_2\!\left(\mathrm{ConvBlock}_{4,\,32}(\mathbf{X})\right),\\
\mathbf{H}_2 &= \mathrm{MaxPool}_2\!\left(\mathrm{ConvBlock}_{32,\,64}(\mathbf{H}_1)\right),\\
\mathbf{H}_3 &= \mathrm{MaxPool}_2\!\left(\mathrm{ConvBlock}_{64,\,128}(\mathbf{H}_2)\right),\\
\mathbf{H}_4 &= \mathrm{ConvBlock}_{128,\,160}(\mathbf{H}_3),\\
\mathbf{H}_5 &= \mathrm{ConvBlock}_{160,\,160}(\mathbf{H}_4),\\
\mathbf{h}   &= \frac{1}{T'}\sum_{t=1}^{T'}\mathbf{H}_{5,t} \;\in \mathbb{R}^{160},\\
f_{\theta}(\mathbf{X}) &= \mathbf{W}_2\,\sigma\!\left(\mathbf{W}_1\,\mathbf{h}
                          + \mathbf{b}_1\right) + \mathbf{b}_2,
\end{aligned}
\]

where $T' = \lfloor T/8 \rfloor$ is the temporal length after three halving max-pooling operations, $\mathbf{W}_1 \in \mathbb{R}^{128\times 160}$, $\mathbf{W}_2 \in \mathbb{R}^{2\times 128}$, and $\sigma(\cdot)$ denotes the SiLU activation. The aggregation step computes a global average over the temporal axis, producing a fixed-length representation regardless of input length $T$. The five-layer hierarchical structure captures both fine-grained local patterns in shallow layers and coarser temporal structures in deeper layers, making it well-suited for detecting momentum bursts and volatility clusters in financial time series~\cite{Borovykh2017Conditional,Zeng2023CNNTransformer}. The architecture functions as a short-term temporal filter, detecting local momentum bursts and volatility clusters within consecutive days, making it well-suited for capturing transient structures in financial time series \cite{Borovykh2017Conditional,Zeng2023CNNTransformer}.

\subsection{Transformer Encoder}
The Transformer baseline captures global temporal dependencies via multi-head
self-attention~\cite{Vaswani2017Attention}. Each input token $\mathbf{x}_t \in
\mathbb{R}^d$ is linearly projected and layer-normalized before being augmented
with sinusoidal positional encoding:
\[
\mathbf{h}_t^{(0)}
= \mathrm{LayerNorm}\!\left(
  \mathbf{W}_{\mathrm{emb}}\mathbf{x}_t + \mathbf{b}_{\mathrm{emb}}
  \right) + \mathbf{p}_t
\;\in \mathbb{R}^{d_{\mathrm{model}}},
\]
where the subscript emb denotes embedding.

Each of the $L=2$ encoder layers performs the following mapping:
\[
\begin{aligned}
\mathrm{Attn}(\mathbf{H})
  &= \mathrm{softmax}\!\left(
     \frac{(\mathbf{H}\mathbf{W}_Q)(\mathbf{H}\mathbf{W}_K)^\top}{\sqrt{d_k}}
     \right)(\mathbf{H}\mathbf{W}_V),\\
\tilde{\mathbf{H}}^{(l)}
  &= \mathrm{LayerNorm}\!\left(
     \mathbf{H}^{(l-1)} + \mathrm{Attn}(\mathbf{H}^{(l-1)})
     \right),\\
\mathbf{H}^{(l)}
  &= \mathrm{LayerNorm}\!\left(
     \tilde{\mathbf{H}}^{(l)}
     + \phi\!\left(\tilde{\mathbf{H}}^{(l)}\mathbf{W}_1^{(l)}\right)\mathbf{W}_2^{(l)}
     \right),
\end{aligned}
\]
where $\mathbf{W}_Q$, $\mathbf{W}_K$, $\mathbf{W}_V$ are query, key, and value
weight matrices, $\phi(\cdot)$ denotes the GELU activation, $d_k =
d_{\mathrm{model}}/n_{\mathrm{heads}}$, and the feed-forward sublayer has inner
dimension $d_{\mathrm{ff}} = 4\,d_{\mathrm{model}}$. We use $n_{\mathrm{heads}}=4$
attention heads with $d_{\mathrm{model}}=64$. After the final encoder layer, the
sequence representation $\mathbf{H}^{(L)} \in \mathbb{R}^{T\times d_{\mathrm{model}}}$
is aggregated via a hybrid pooling scheme that averages the final token with the
global mean:
\[
\mathbf{h}_{\mathrm{agg}}
= \frac{1}{2}\!\left(
  \mathbf{h}_T^{(L)} + \frac{1}{T}\sum_{t=1}^{T}\mathbf{h}_t^{(L)}
  \right),
\]
and mapped to logits via a two-layer feed-forward head:
\[
f_{\theta}(\mathbf{X})
= \mathbf{W}_2\,\sigma\!\left(\mathbf{W}_1\,\mathbf{h}_{\mathrm{agg}}
  + \mathbf{b}_1\right) + \mathbf{b}_2,
\]
where $\mathbf{W}_1 \in \mathbb{R}^{128\times d_{\mathrm{model}}}$,
$\mathbf{W}_2 \in \mathbb{R}^{2\times 128}$, and $\sigma(\cdot)$ denotes the SiLU activation. The self-attention mechanism enables the model to attend selectively to informative subsequences regardless of their position in the window~\cite{Paul2024TransformerFinance,Zeng2023CNNTransformer}.

\subsection{Training Objective and Optimization}
\label{app:training}
All models---LSTM, CNN, Transformer, and NODE---are trained under a unified optimization 
protocol. Each model minimizes the binary cross-entropy loss with $L_1$ regularization:
\[
\mathcal{L}(\theta)
= -\frac{1}{N}\sum_{i=1}^N \sum_{k=1}^{2} y_{ik}
  \log\!\left(
  \frac{\exp(f_{\theta}(\mathbf{X}_i)_k)}
       {\sum_{j=1}^{2}\exp(f_{\theta}(\mathbf{X}_i)_j)}
  \right)
  + \lambda \sum_{i} |\theta_i|,
\]
where $\lambda = 10^{-5}$. All models are optimized using AdamW with learning rate $10^{-3}$, weight decay $10^{-6}$, and batch size $1{,}024$. Gradient norms are clipped to $\|\nabla_\theta\|_2 \le 1$, and the learning rate is decayed by an exponential schedule with $\gamma = 0.995$ per epoch. All models are trained for $1{,}000$ epochs; checkpoints are saved only during the second half of training (epoch $\geq 500$), and the checkpoint with the highest validation AP is selected for final evaluation. For the NODE, gradients through the ODE solver are computed via the adjoint-state 
method \cite{Chen2018NODE}.

\section{Simulations and Proofs in Section \ref{sec:SDE}}\label{app:proof_SDE}

To reach the goal of finding the solution of FPT distribution under the proposed set-up, we need some lemmas before that.
\begin{lemma}\label{lem:MGF_X_t}
The MGF of $X_t$ is given by
\[
\ex{e^{\theta X_t }}=e^{\theta\mu t+\frac{1}{2}\theta^2\sigma^2 t-\lambda t }\left(\sum_{n=0}^\infty \frac{1}{n!}\left(\lambda t\frac{\lambda_2}{\lambda_2 - \theta}\right)^n \left(\frac{p\lambda_1}{\lambda_1 - n \theta}+\frac{q\lambda_1'}{\lambda_1' + n \theta}\right)\right)
\] 
\end{lemma}
\begin{proof}
The moment generating function (MGF) of the total jump size, conditional on \( N_t = n \), is given by the product of the MGFs of the two components:
\[
M_{\sum_{i=1}^n Y_i \mid N_t = n}(u) = M_{nZ}(u) \cdot M_{\sum_{i=1}^n \epsilon_i}(u),
\]
where
\[
M_{nZ}(u) = \frac{p \lambda_1}{\lambda_1 - n u} + \frac{q \lambda_1'}{\lambda_1' + n u}, \quad \text{for } -\frac{\lambda_1'}{n} < u < \frac{\lambda_1}{n},
\]
and
\[
M_{\sum_{i=1}^n \epsilon_i}(u) = \left( \frac{\lambda_2}{\lambda_2 - u} \right)^n, \quad \text{for } u < \lambda_2.
\]
Thus:
\[
M_{\sum_{i=1}^n Y_i \mid N_t = n}(u) = \left(\frac{p\lambda_1}{\lambda_1 - n u}+\frac{q\lambda_1'}{\lambda_1' + n u}\right)  \left(\frac{\lambda_2}{\lambda_2 - u}\right)^n.
\]
The unconditional MGF is obtained by taking the expectation over \( N_t \), using the Poisson probabilities:
\[
\mathbb{P}(N_t = n) = \frac{(\lambda t)^n}{n!} e^{-\lambda t}.
\]
Hence, the MGF becomes:
\begin{align*}
M_{\sum_{i=1}^{N_t} Y_i}(u) &=  \sum_{n=0}^\infty \frac{(\lambda t)^n}{n!}e^{-\lambda t} \left(\frac{p\lambda_1}{\lambda_1 - n u}+\frac{q\lambda_1'}{\lambda_1' + n u}\right)  \left(\frac{\lambda_2}{\lambda_2 - u}\right)^n\\
&=e^{-\lambda t}\sum_{n=0}^\infty \frac{1}{n!}\left(\lambda t\frac{\lambda_2}{\lambda_2 - u}\right)^n \left(\frac{p\lambda_1}{\lambda_1 - n u}+\frac{q\lambda_1'}{\lambda_1' + n u}\right)
\end{align*}
Thus, the MGF for the process $X_t$ then can be calculated by
\[
\ex{e^{\theta X_t }}=e^{\theta\mu t+\frac{1}{2}\theta^2\sigma^2 t-\lambda t }\left(\sum_{n=0}^\infty \frac{1}{n!}\left(\lambda t\frac{\lambda_2}{\lambda_2 - \theta}\right)^n \left(\frac{p\lambda_1}{\lambda_1 - n \theta}+\frac{q\lambda_1'}{\lambda_1' + n \theta}\right)\right)
\]
\end{proof}
Given the parameters $\lambda_1$ and $\lambda_2,$ we write the summation part of above MGF as
\[
S(\theta, \lambda t) := \sum_{n=0}^\infty \frac{1}{n!} \left(\lambda t \frac{\lambda_2}{\lambda_2 - \theta}\right)^n  \left(\frac{p\lambda_1}{\lambda_1 - n \theta}+\frac{q\lambda_1'}{\lambda_1' + n \theta}\right).
\]

In the standard jump-diffusion framework established in \cite{kou2002jump, kou2003first}, the independence of jump components derives a straightforward closed-form expression. In our generalized model, the introduction of correlated jumps significantly increases the complexity, making direct integration less tractable for practical applications. To maintain the elegant tractability characteristic of the original Kou framework, we approximate moment-generating function (MGF) by employing a Taylor expansion. This approach allows us to represent the MGF as a single exponential term $e^{G(\theta)t}$, effectively linearizing the impact of correlated jumps. By doing so, we derive a closed-form formula that is both computationally efficient and structurally analogous to classical results, ensuring that our model remains accessible for real-time financial engineering.

\begin{lemma}\label{lem:MGF_X_t_approx}
The MGF of $X_t$ can be linearly approximated by $\mathbb{E}[e^{\theta X_t}] = e^{G(\theta)t}$ such that
\[
G(\theta) = \mu\theta + \frac{1}{2}  \sigma^2\theta^2 - \lambda + \lambda \frac{\lambda_2}{\lambda_2 - \theta} + \left(\frac{p}{\lambda_1}-\frac{q}{\lambda_1'}\right)\frac{\theta \lambda \lambda_2}{\lambda_2 - \theta},
\]
which has two positive roots for any values of $\alpha>0$.
\end{lemma}
\begin{proof}
In \cite{kou2003first}, the summation can be calculated directly. Here, it doesn't work so we use Taylor approximations instead. We apply a Taylor expansion and, following similar calculations as in \cite{kou2003first}, we obtain the following expression for $S(\theta,\lambda t)$. The first summation takes the form
\begin{align*}
S(\theta, \lambda t) &\approx e^{\lambda t \frac{\lambda_2}{\lambda_2 - \theta}}\left(p\left( 1 + \frac{\theta \lambda t \lambda_2}{\lambda_1 (\lambda_2 - \theta)} \right)+q\left( 1 - \frac{\theta \lambda t \lambda_2}{\lambda_1' (\lambda_2 - \theta)} \right)\right)\\
&=e^{\lambda t \frac{\lambda_2}{\lambda_2 - \theta}} \left( 1 + \left(\frac{p}{\lambda_1}-\frac{q}{\lambda_1'}\right)\frac{\theta \lambda t \lambda_2}{\lambda_2 - \theta} \right).
\end{align*}
There for the MGF for $X_t$ is
\[
\mathbb{E}[e^{\theta X_t}] \approx e^{\left(\theta \mu  + \frac{1}{2} \theta^2 \sigma^2  +\lambda \left(\frac{\lambda_2}{\lambda_2 - \theta}-1\right)\right)t}\left( 1 + \left(\frac{p}{\lambda_1}-\frac{q}{\lambda_1'}\right)\frac{\theta \lambda t \lambda_2}{\lambda_2 - \theta} \right).
\]
Using the approximation, the MGF becomes
\[
\mathbb{E}[e^{\theta X_t}] \approx e^{\left( \theta \mu + \frac{1}{2} \theta^2 \sigma^2 - \lambda + \lambda \frac{\lambda_2}{\lambda_2 - \theta} + \left(\frac{p}{\lambda_1}-\frac{q}{\lambda_1'}\right)\frac{\theta \lambda \lambda_2}{\lambda_2 - \theta} \right)t}.
\]
Regarding the last statement, consider the function $G(\theta)$
\[
G(\theta) = \theta \mu + \frac{1}{2} \theta^2 \sigma^2 - \lambda + \lambda \frac{\lambda_2}{\lambda_2 - \theta} + \left(\frac{p}{\lambda_1}-\frac{q}{\lambda_1'}\right)\frac{\theta \lambda \lambda_2}{\lambda_2 - \theta}.
\]
where $\mu\in\mathbb{R},$ $\sigma>0,$ $\lambda,\lambda_1,\lambda_1',\lambda_2>0.$ Note that 
\[
G(0)=-\lambda+\lambda=0.
\]
We consider the positive values of $\theta$. Over the interval $0<\theta<\lambda_2,$ it is easy to see that $G$ monotonically increases as
\[
G'(\theta) = \mu + \theta \sigma^2 + \frac{\lambda \lambda_2 + \left(\frac{p}{\lambda_1} - \frac{q}{\lambda_1'}\right) \lambda \lambda_2^2}{(\lambda_2 - \theta)^2}>0,
\]
given the condition that
\[
\frac{p}{\lambda_1} - \frac{q}{\lambda_1'}>0.
\]
Similarly, under the same condition, 
\[
\lim_{\theta\to\lambda_2-}G(\theta)=\infty,
\]
For the other interval, $\lambda_2<\theta<\infty,$ again, $G(\theta)$ increases monotonically. Moreover, 
\[
\lim_{\theta\to\lambda_2+}G(\theta)=-\infty,
\]
Therefore, as before, we have two positive roots $\theta_1$ and $\theta_2$ for the equation $G(\theta)=\alpha$ for any values of $\alpha>0.$

\end{proof}
This allows us to calculate the infinitesimal generator of the JD and eventually its Laplace transform.
\begin{theorem}\label{thm:inf_gen}
The infinitesimal generator is given by
\begin{equation}
    \mathcal{L} u(x) = \frac{1}{2} \sigma^2 u''(x) + \mu u'(x) + \lambda \mathbb{E}_Z \left[ \int_{-\infty}^{\infty} (u(x + Z + y) - u(x)) f_{\epsilon \mid Z}(y \mid Z) dy \right]\label{eq:inf_gen}
\end{equation}
\end{theorem} 
\begin{proof}
Recall the definition of infinitesimal generator,
\begin{equation}
    \mathcal{L} u(x) = \lim_{t \to 0} \frac{\mathbb{E}[u(X_t) \mid X_0 = x] - u(x)}{t}.
\end{equation}
If no jump occurs, the process follows a standard diffusion with drift
\begin{equation}
    X_t \approx x + \mu t + \sigma W_t.
\end{equation}
Using Itô's Lemma expansion
\begin{equation}
    \mathbb{E}[u(X_t)] = u(x) + \mathbb{E}[\mu t u'(x)] + \mathbb{E} \left[ \frac{1}{2} \sigma^2 t u''(x) \right] + O(t^2).
\end{equation}
Since \( \mathbb{E}[W_t] = 0 \) and \( \mathbb{E}[W_t^2] = t \), we obtain
\begin{equation}
    \mathbb{E}[u(X_t)] = u(x) + \mu t u'(x) + \frac{1}{2} \sigma^2 t u''(x) + O(t^2).
\end{equation}
Thus, the contribution to the infinitesimal generator is
\begin{equation}
    \mathcal{L}_{\text{diffusion}} u(x) = \frac{1}{2} \sigma^2 u''(x) + \mu u'(x).
\end{equation}
Using the law of iterated expectations
\begin{equation}
    \mathbb{E}[u(X_t)] = \mathbb{E}_Z [ \mathbb{E}[u(X_t) \mid Z] ].
\end{equation}
Since $N_t$ follows a Poisson process
\begin{align*}
    \mathbb{E}[u(X_t) \mid X_0 = x] &= (1 - \lambda t) u(x) \\
    &+ \lambda t \mathbb{E}_Z \left[ \mathbb{E}_\epsilon [ u(x + Z + \epsilon) \mid Z ] \right] + O(t^2).
\end{align*}
Dividing by $t$ and letting $t \to 0$ gives the desired expression.
\end{proof}
\begin{proof}[Proof of Theorem \ref{thm:laplace}]
We take the auxiliary function $u$ such that, for any $b>0,$
\[
u(x):=\begin{cases}
1 & x\geq b\\
A_1e^{-\beta_1(b-x)}+B_1e^{-\beta_2(b-x)} & x<b
\end{cases}.
\]
where $A_1=\frac{\lambda_1-\beta_1}{\lambda_1}\frac{\beta_2}{\beta_2-\beta_1}, B_1=\frac{\beta_2-\lambda_1}{\lambda_1}\frac{\beta_1}{\beta_2-\beta_1}.$ Note $0\leq u(x)\leq 1$, bounded, as $\beta_1,\beta_2>0.$ Then, integrating \(u(x)\) in two regions, $(-\infty,b-x]$ and $[b-x,\infty),$ gives \(-\alpha u(x)+\mathcal{L}u(x)=0\) for all $x<b$ as in \cite{kou2003first}. The function \( u \) is continuous but not \( C^2 \). However, we can approximate it by a sequence of functions \( \{u_n(x)\} \) that converge pointwise to \( u(x) \) for all \( x \). We then consider the process \( \{e^{-\alpha t} u_n(X_t) : t \geq 0\} \) and apply It\^o's formula for jump processes. For \( u(x) \), there exists a sequence \( \{u_n(x)\}_{n=1}^\infty \) such that--- 1. each \( u_n(x) \in C^2(\mathbb{R}) \), i.e., is twice continuously differentiable, 2. \( u_n(x) = u(x) \) for \( x \leq b - \frac{1}{n} \), 3. \( u_n(x) = 1 \) for \( x \geq b \), and 4. \( 0 \leq u_n(x) \leq 1 \), and \( u_n(x) \to u(x) \) uniformly. Note that we can impose a bound \( 0 \leq u_n(x) \leq 1 \), which differs from the approach in \cite{kou2003first}. This distinction arises because we define \( u_n(x) = u(x) \) for \( x \leq b - \frac{1}{n} \), whereas in \cite{kou2003first}, the condition \( u_n(x) = u(x) \) is applied for \( x \leq b \). Since the conditional jump density $f_{\epsilon|Z}(y|Z)$ simplifies to $f_\epsilon(y) = \lambda_2 e^{-\lambda_2 y} 1_{y \geq 0}$, the infinitesimal generator \( \mathcal{L} \) of \( X_t \) applied to a function \( u(x) \) is given by
\[
\mathcal{L}u(x) = \mu u'(x) + \frac{1}{2} \sigma^2 u''(x) + \lambda \mathbb{E}_Z\left[ \int_0^{\infty} \left(u(x+Z+y) - u(x)\right) \lambda_2 e^{-\lambda_2 y} \, dy \right],
\]
where \( Z \) is a random variable with exponential tails. Fix \( x < b \). We can apply the same idea in \cite{kou2003first} to derive 
\[\left| \alpha u_n(x) - \mathcal{L} u_n(x) \right|\leq \lambda \mathbb{E}_Z\left[\int^{b-x-Z}_{b-x-Z-\frac{1}{n}}|u_n(x+Z+y)-u(x+Z+y)|\lambda_2 e^{-\lambda_2 y}dy\right]\]

Then, using $|u_n-u|\leq 1$ along with the identity
\[ 
\frac{\lambda_2 (1 + \bar{Z}\beta_1)}{\lambda_2 - \beta_1} A_1 + \frac{\lambda_2 (1 + \bar{Z}\beta_2)}{\lambda_2 - \beta_2} B_1 = 1,
\] 
where $\bar{Z} = \frac{p}{\lambda_1} - \frac{q}{\lambda'_1}$,
\begin{align*}
\left| \alpha u_n(x) - \mathcal{L} u_n(x) \right| &\leq \lambda \mathbb{E}_Z \left[ \int_{b - x - Z - \frac{1}{n}}^{b - x - Z} \lambda_2 e^{-\lambda_2 y} \, dy \right] \\
&= \lambda \mathbb{E}_Z \left[ e^{-\lambda_2 (b - x - Z - \frac{1}{n})} - e^{-\lambda_2 (b - x - Z)} \right] \\
&\leq \frac{\lambda \lambda_2}{n} \mathbb{E}_Z \left[ e^{-\lambda_2 (b - x - Z)} \right].
\end{align*}
Since \( Z \) has exponential tails and \( -\lambda_2 \in (-\lambda_1', \lambda_1) \), the expectation is finite. Therefore,
\[
\left| \alpha u_n(x) - \mathcal{L} u_n(x) \right| \leq \frac{C}{n} \to 0
\]
uniformly for \( x < b \). Let
\[
\tau_b = \inf \{ t \geq 0 : X_t \geq b \}.
\]
Applying It\^o’s formula for jump-diffusions to \( e^{-\alpha t} u_n(X_t) \), we obtain
\[
M_t^n := e^{-\alpha (t \wedge \tau_b)} u_n(X_{t \wedge \tau_b}) - \int_0^{t \wedge \tau_b} e^{-\alpha s} \left( -\alpha u_n(X_s) + \mathcal{L} u_n(X_s) \right) ds,
\]
where \( M_t^n \) is a local martingale with initial value \( M_0^n = u_n(0) = u(0) \). Consequently, we have the bound
\[
|M_t^n| \leq 1 + \frac{C}{n} t.
\]
It follows from the dominated convergence theorem that the family \( \{ M_t^n : t \geq 0 \} \) is a local martingale. Moreover, by dominated convergence for stochastic integrals, we have \( u_n \to u \) and \( \mathcal{L} u_n \to \mathcal{L} u \), implying that \( e^{-\alpha t} u(X_t) \) is a local martingale. Then, by the Optional Stopping Theorem (OST) from \cite{Doob71},
\[
u(x) = \mathbb{E}_x \left[ e^{-\alpha \tau_b} \right].
\]
\end{proof}

\subsection{Laplace Inversion of Theorem \ref{thm:laplace}}\label{app:laplace_inv}
Using the integration by parts, the Laplace transform of $\text{P}(\tau_b\leq t)$ is
\[
\int_0^\infty e^{-\alpha t}\mathbb{P}(\tau_b\leq t)dt=\frac{1}{\alpha}\int_0^\infty e^{-\alpha t}d\mathbb{P}(\tau_b\leq t)=\frac{1}{\alpha}\mathbb{E}[e^{-\alpha \tau_b}].
\]
Since the distributions of first passage times are expressed in terms of Laplace transforms, numerical inversion is required for practical application. To achieve this, we employ the Gaver--Stehfest algorithm. For any bounded, real-valued function $f$ defined on $[0, \infty)$ that is continuous at $t$, the function can be recovered as:
\[
f(t) = \lim_{n \to \infty} \tilde{f}_n(t)
\]
where the $n$-order approximation $\tilde{f}_n(t)$ is given by:
\[
\tilde{f}_n(t) = \frac{\ln(2)}{t} \frac{(2n)!}{n!(n-1)!} \sum_{k=0}^n (-1)^k \binom{n}{k} \hat{f} \left( (n+k) \frac{\ln(2)}{t} \right)
\]
where $\hat{f}$ denotes the Laplace transform of $f$.
The Gaver--Stehfest algorithm offers several distinct advantages:
\begin{itemize}
    \item[\textbf{(a)}] \textbf{Implementation Simplicity:} It is straightforward to program, often requiring only a few lines of code.
    \item[\textbf{(b)}] \textbf{Rapid Convergence:} The algorithm typically converges effectively for relatively small values of $n$.
    \item[\textbf{(c)}] \textbf{Numerical Stability:} When high-accuracy computation is employed, the algorithm is stable, meaning small perturbations in initial inputs do not lead to dramatic changes in the final results.
\end{itemize}

The primary disadvantage of the algorithm is the requirement for high-precision arithmetic. Because $\tilde{f}_n$ involves factorials and alternating signs, precision is necessary to reduce the risk of cancellation errors.

Using the Laplace transform formula in conjunction with the Gaver--Stehfest algorithm, it is straightforward to compute the marginal and joint distributions of the first passage times for the double exponential jump-diffusion process. As a numerical illustration, we compute $\mathbb{P}(\tau_b \leq t)$ using the following parameter values: $b = 0.3$, $\mu = 0.1$, $\sigma = 0.2$, $p = 0.5$, $\lambda_1 = 1 / 0.02$, $\lambda_1' = 1 / 0.03$, $\lambda_2 = 1 / 0.01$, $\lambda = 0.01$, and $t = 1$. The results are presented in Table \ref{tab:numerical}. 
\begin{table}[t]
\caption{Simulation.}
\centering
\begin{adjustbox}{max width=\linewidth}
\begin{tabular}{l c}
\toprule\toprule
$n$ &  \(\mathbb{P}(\tau_b\leq t)\) \\
\midrule
1 & $0.45070$ \\
2 & $0.36499$ \\
3 & $0.32925$ \\
4 & $0.30952$ \\
5 & $0.29700$ \\
6 & $0.28834$ \\  
7 & $0.28199$ \\
8 & $0.27713$\\
9 & $0.27330$ \\
10 & $0.27020$ \\
11 & $0.26763$ \\
12 & $0.26548$ \\
13 & $0.26365$ \\
14 & $0.26207$ \\
15 & $0.26069$ \\
16 & $0.25948$ \\
17 & $0.25841$ \\
18 & $0.25742$ \\
19 & $0.25658$ \\
20 & $0.25520$ \\
\midrule
\makecell[l]{50000 \\ Monte Carlo} & $0.25494$\\
95\% C.I. & $[0.25112, 0.25876]$\\
\bottomrule\bottomrule
\end{tabular}
\end{adjustbox}
\label{tab:numerical}
\end{table}
A comparative analysis with Monte Carlo simulations demonstrates that our approach not only remains computationally accurate but also converges closely to the simulation results, validating the proposed framework.

\section{Robustness of Neural Network Models Across Different Settings}
\label{app:full_results}

Precision quantifies the reliability of the model by calculating the ratio of correctly predicted surges (True Positives) to the total number of positive signals generated. Recall assesses the model's coverage by calculating the ratio of True Positives to the total number of actual surges realized in the dataset.

To assess whether the performance advantage of neural network-based and especially NODE approaches generalizes beyond the primary configuration, we evaluate all models across all combinations of past window length $T_\mathrm{past} \in \{10, 20, 30\}$ and prediction horizon $H \in \{10, 20\}$, yielding six configurations per dataset. Tables~\ref{tab:robustness_merged} report the test-set AP as a function of $T_\mathrm{past}$ for each horizon, on KOSDAQ and S\&P 500 respectively. NODE consistently achieves the highest AP across all configurations and both markets, suggesting that its implicit regularization benefit is not specific to a particular window or horizon choice but reflects a more general inductive advantage on noisy financial time series.


To assess whether the observed advantage of the neural network-based models, especially NODE reflects such robustness rather than strategy-specific tuning, we evaluated all four architectures (CNN, LSTM, Transformer, NODE) across all combinations of past window length $T_\mathrm{past} \in \{20, 30\}$ and prediction horizon $H \in \{10, 20\}$, yielding four configurations per dataset. We further extend the evaluation, KOSDAQ, IWM (iShares Russell~2000 ETF), and S\&P 500 , resulting in eight dataset-configuration combinations in total.

Results are reported in Table~\ref{tab:robustness_merged}. Across all configurations, NODE consistently achieves the highest test-set AP. This consistency indicates that the advantage of continuous-time dynamics is not tied to a particular choice of window length, prediction horizon, or market, but instead reflects a stable inductive bias that improves generalization in noisy financial time series.

\begin{table}[ht]
\centering
\caption{Robustness comparison of neural network models across datasets for all $(T_\mathrm{past}, H)$ configurations}
\label{tab:robustness_merged}
\resizebox{\textwidth}{!}{%
\begin{tabular}{ll|ccc|ccc|ccc}
\toprule\toprule
& & \multicolumn{3}{c|}{\textbf{KOSDAQ}} & \multicolumn{3}{c|}{\textbf{Russell 2000 ETF (IWM)}} & \multicolumn{3}{c}{\textbf{S\&P 500}} \\
\textbf{Strategy} & \textbf{Model} & \textbf{Pre.} & \textbf{Rec.} & \textbf{AP} & \textbf{Pre.} & \textbf{Rec.} & \textbf{AP} & \textbf{Pre.} & \textbf{Rec.} & \textbf{AP} \\
\hline

(20,10) & LSTM        & 0.0795 & 0.4455 & 0.0798 & 0.1140 & 0.6349 & 0.1250 & 0.0202 & 0.4396 & 0.0206 \\
        &             & ($\pm$.0009) & ($\pm$.0178) & ($\pm$.0018) & ($\pm$.0042) & ($\pm$.0411) & ($\pm$.0051) & ($\pm$.0007) & ($\pm$.0372) & ($\pm$.0008) \\
        & CNN         & 0.0746 & 0.4786 & 0.0767 & 0.1187 & 0.6502 & 0.1321 & 0.0232 & 0.4911 & 0.0276 \\
        &             & ($\pm$.0000) & ($\pm$.0044) & ($\pm$.0004) & ($\pm$.0010) & ($\pm$.0086) & ($\pm$.0007) & ($\pm$.0020) & ($\pm$.0127) & ($\pm$.0022) \\
        & Transformer & 0.0695 & 0.4828 & 0.0715 & 0.1094 & 0.6225 & 0.1157 & 0.0199 & 0.4196 & 0.0228 \\
        &             & ($\pm$.0007) & ($\pm$.0085) & ($\pm$.0008) & ($\pm$.0009) & ($\pm$.0103) & ($\pm$.0046) & ($\pm$.0009) & ($\pm$.0061) & ($\pm$.0018) \\
        & NODE        & 0.1055 & 0.4661 & \textbf{0.1100} & 0.1426 & 0.7411 & \textbf{0.1903} & 0.0290 & 0.5295 & \textbf{0.0454} \\
        &             & ($\pm$.0013) & ($\pm$.0132) & ($\pm$.0021) & ($\pm$.0022) & ($\pm$.0049) & ($\pm$.0016) & ($\pm$.0017) & ($\pm$.0467) & ($\pm$.0021) \\

\hline
(20,20) & LSTM        & 0.1670 & 0.4192 & 0.1633 & 0.2256 & 0.6572 & 0.2455 & 0.0610 & 0.4544 & 0.0592 \\
        &             & ($\pm$.0065) & ($\pm$.0174) & ($\pm$.0053) & ($\pm$.0045) & ($\pm$.0089) & ($\pm$.0128) & ($\pm$.0008) & ($\pm$.0094) & ($\pm$.0010) \\
        & CNN         & 0.1387 & 0.4644 & 0.1391 & 0.2142 & 0.6044 & 0.2227 & 0.0656 & 0.5047 & 0.0730 \\
        &             & ($\pm$.0006) & ($\pm$.0069) & ($\pm$.0003) & ($\pm$.0008) & ($\pm$.0132) & ($\pm$.0031) & ($\pm$.0006) & ($\pm$.0030) & ($\pm$.0013) \\
        & Transformer & 0.1417 & 0.4651 & 0.1421 & 0.2005 & 0.6015 & 0.1878 & 0.0604 & 0.4453 & 0.0622 \\
        &             & ($\pm$.0046) & ($\pm$.0043) & ($\pm$.0034) & ($\pm$.0006) & ($\pm$.0057) & ($\pm$.0026) & ($\pm$.0007) & ($\pm$.0094) & ($\pm$.0027) \\
        & NODE        & 0.1850 & 0.4462 & \textbf{0.1873} & 0.2507 & 0.7213 & \textbf{0.3078} & 0.0718 & 0.6299 & \textbf{0.1083} \\
        &             & ($\pm$.0024) & ($\pm$.0042) & ($\pm$.0007) & ($\pm$.0013) & ($\pm$.0095) & ($\pm$.0024) & ($\pm$.0015) & ($\pm$.0456) & ($\pm$.0026) \\

\hline
(30,10) & LSTM        & 0.0712 & 0.4608 & 0.0716 & 0.1123 & 0.6013 & 0.1161 & 0.0236 & 0.4256 & 0.0234 \\
        &             & ($\pm$.0008) & ($\pm$.0099) & ($\pm$.0003) & ($\pm$.0033) & ($\pm$.0121) & ($\pm$.0027) & ($\pm$.0006) & ($\pm$.0221) & ($\pm$.0006) \\
        & CNN         & 0.0761 & 0.4634 & 0.0771 & 0.1222 & 0.6329 & 0.1337 & 0.0251 & 0.4220 & 0.0278 \\
        &             & ($\pm$.0006) & ($\pm$.0146) & ($\pm$.0008) & ($\pm$.0012) & ($\pm$.0090) & ($\pm$.0025) & ($\pm$.0013) & ($\pm$.0335) & ($\pm$.0005) \\
        & Transformer & 0.0709 & 0.4810 & 0.0731 & 0.1100 & 0.6055 & 0.1115 & 0.0228 & 0.4159 & 0.0237 \\
        &             & ($\pm$.0004) & ($\pm$.0011) & ($\pm$.0013) & ($\pm$.0017) & ($\pm$.0188) & ($\pm$.0017) & ($\pm$.0015) & ($\pm$.0209) & ($\pm$.0010) \\
        & NODE        & 0.1059 & 0.4682 & \textbf{0.1088} & 0.1384 & 0.7520 & \textbf{0.1871} & 0.0270 & 0.4664 & \textbf{0.0382} \\
        &             & ($\pm$.0051) & ($\pm$.0388) & ($\pm$.0021) & ($\pm$.0022) & ($\pm$.0138) & ($\pm$.0025) & ($\pm$.0051) & ($\pm$.0736) & ($\pm$.0007) \\

\hline
(30,20) & LSTM        & 0.1374 & 0.4329 & 0.1360 & 0.2032 & 0.5699 & 0.2082 & 0.0648 & 0.4053 & 0.0626 \\
        &             & ($\pm$.0037) & ($\pm$.0262) & ($\pm$.0017) & ($\pm$.0016) & ($\pm$.0056) & ($\pm$.0020) & ($\pm$.0012) & ($\pm$.0082) & ($\pm$.0020) \\
        & CNN         & 0.1393 & 0.4549 & 0.1383 & 0.2221 & 0.5941 & 0.2299 & 0.0717 & 0.4249 & 0.0698 \\
        &             & ($\pm$.0011) & ($\pm$.0199) & ($\pm$.0014) & ($\pm$.0035) & ($\pm$.0191) & ($\pm$.0033) & ($\pm$.0034) & ($\pm$.0243) & ($\pm$.0051) \\
        & Transformer & 0.1352 & 0.4591 & 0.1401 & 0.2036 & 0.5804 & 0.2008 & 0.0662 & 0.4240 & 0.0649 \\
        &             & ($\pm$.0004) & ($\pm$.0078) & ($\pm$.0006) & ($\pm$.0016) & ($\pm$.0046) & ($\pm$.0049) & ($\pm$.0021) & ($\pm$.0145) & ($\pm$.0030) \\
        & NODE        & 0.1857 & 0.4361 & \textbf{0.1830} & 0.2538 & 0.7336 & \textbf{0.3135} & 0.0714 & 0.4797 & \textbf{0.0765} \\
        &             & ($\pm$.0038) & ($\pm$.0097) & ($\pm$.0023) & ($\pm$.0062) & ($\pm$.0231) & ($\pm$.0019) & ($\pm$.0019) & ($\pm$.0421) & ($\pm$.0063) \\

\bottomrule\bottomrule
\end{tabular}%
}
\end{table}

\section{Stochastic Models}\label{sec:benchmark}
Our baseline stochastic models are selected to reflect two fundamental and interpretable structures in asset dynamics. Geometric Brownian Motion (GBM) provides a minimal model in which short-horizon log returns are Gaussian with variance growing linearly in time, allowing a clear separation between directional drift and volatility-driven uncertainty. This structure offers a transparent reference for how much price movement can be explained purely by continuous compounding risk. The Ornstein–Uhlenbeck (OU) process, applied to deviations of log prices from a local mean, introduces a restoring force that captures the tendency of prices to revert after temporary dislocations, generating asymmetric rebound patterns that GBM cannot express. Together, these models span two opposing regimes—persistent trend and mean reversion—while remaining analytically tractable enough to deliver explicit transition behavior for Monte Carlo prediction. Their continuous diffusion nature, however, precludes discontinuous moves, motivating comparison with a JD designed to account for abrupt short-horizon surges. The details of the two models are described below.

For both Geometric Brownian Motion (GBM) and Orstein-Uhlenbeck (OU) processes, we use Monte Carlo simulation to estimate the probability of a surge within a future horizon. More precisely, if the simulated prices go above the bar for the surge during any day in the horizon window, we count it as positive for that simulation, otherwise negative. Then the Monte Carlo simulation provides a value between 0 and 1, which can be interpreted as a confidence that a surge will occur according the model. We use a hyperparameter probability threshold as a decision boundary for this classification. 

GBM serves as one of our primary baseline. Using GBM, we define the asset price $S_t$ on day $t$ via SDEs:
\[
dS_t = \mu S_t dt + \sigma S_t dW_t
\]
where $\mu$ represents the constant drift and $\sigma$ the volatility. In our implementation, we calibrate the models using a rolling window
  of $N$ daily closing prices $\{S_t, S_{t+1}, \dots,
  S_{t+N-1}\}$. We utilize the property that log-returns $r_i = \ln(S_i /
  S_{i-1})$ are independent and identically distributed (i.i.d.)
  following a normal distribution:
  $$ r_i \sim \mathcal{N}\left( \left(\mu -
  \frac{1}{2}\sigma^2\right)\Delta t, \sigma^2 \Delta t \right) $$
  Let $\bar{r}$ be the sample mean and $s_r^2$ be the unbiased
  sample variance of the log-returns. Then the volatility is estimated as $\hat{\sigma} = \sqrt{\frac{s_r^2}{\Delta t}}$. For the drift, since $\bar{r} = (\mu - \frac{1}{2}\sigma^2)\Delta t$, we solve for $\mu$:
      $$ \hat{\mu} = \frac{\bar{r}}{\Delta t} +
  \frac{1}{2}\hat{\sigma}^2 $$
  Using these estimates, we simulate $M$ paths over a horizon $H$.
  For each path $j \in \{1, \dots, M\}$, the price at step $k$ is:
  $$ S_{t+k}^{(j)} = S_{t} \exp \left( \sum_{i=1}^{k} \left[
  \left(\hat{\mu} - \frac{1}{2}\hat{\sigma}^2\right)\Delta t +
  \hat{\sigma}\sqrt{\Delta t} \epsilon_{i}^{(j)} \right] \right),
  \quad \epsilon_i^{(j)} \sim \mathcal{N}(0, 1) $$

Note that while the first passage time $T_b = \inf\{t \geq 0 \mid S_t \geq b\}$ for a barrier $b > S_0$ has a known analytical distribution (see for instance \cite{Shreve2}):
\begin{equation}
\mathbb{P}(T_b \leq t) = 1 - \Phi\left( \frac{\ln(b/S_0) - (\mu - \frac{\sigma^2}{2})t}{\sigma\sqrt{t}} \right)+e^{\frac{2(\mu - \sigma^2/2)\ln(b/S_0)}{\sigma^2}} \Phi\left( \frac{-\ln(b/S_0) - (\mu-\frac{\sigma^2}{2})t}{\sigma\sqrt{t}} \right)
\end{equation}
we elect to use Monte Carlo simulation for surge prediction because of the discrete nature of our data. The analytical formula assumes continuous monitoring of the price, whereas our trading signals are generated from discrete daily closing prices. By simulating paths and checking for breaches only at discrete $\Delta t$ intervals, we avoid the systematic overestimation of surge probabilities inherent in continuous-time models.

To model rebound surges where a stock's price mean-reverts after a deviation, we employ the Ornstein-Uhlenbeck (OU) process. We model the log-price $y_t = \ln(S_t)$ as an
  OU process that reverts toward a local
  equilibrium $\bar{y}$, defined as the sample mean of log-prices
  over the prior window:
  $$\bar{y} = \frac{1}{N} \sum_{i=1}^{N} \ln(S_i)$$
  To facilitate parameter estimation and simulation, we perform a
  change of variable to the centered log-price deviation, $x_t =
  y_t - \bar{y}$. By construction, this transformed process
  reverts toward an equilibrium of zero, governed by the SDE:
  $$dx_t = -\kappa x_t dt + \sigma dW_t$$
  where $\kappa$ represents the speed of reversion to the local
  average $\bar{y}$, and $\sigma$ represents the diffusion
  (volatility) of the log-price. To calibrate $\kappa$ and $\sigma$ from daily data, we treat the process as a discrete-time AR(1) process:
\begin{equation}
x_{t+\Delta t} = \beta x_t + \epsilon_t, \quad \epsilon_t \sim \mathcal{N}(0, \sigma_{\text{res}}^2)
\end{equation}
where $\sigma_{\text{res}}$ is the standard deviation of the residuals and $\Delta t$ is the time between two consecutive prices (one day in our case).
The decay factor $\beta$ is estimated via Ordinary Least Squares (OLS) through the origin, $\hat{\beta} = \frac{\sum_{i=2}^N x_i x_{i-1}}{\sum_{i=2}^N
      x_{i-1}^2}$. We then recover the continuous-time parameters:
\begin{equation}
 \hat{\kappa} = -\frac{\ln(\hat{\beta})}{\Delta t}, \quad \hat{\sigma} = \sqrt{\frac{2\hat{\kappa} \sigma_{\text{res}}^2}{1 -e^{-2\hat{\kappa} \Delta t}}}
\end{equation}

Paths are generated via the exact transition density:
  $$ x_{t+\Delta t} \sim \mathcal{N}\left( x_t
  e^{-\hat{\kappa}\Delta t},
  \frac{\hat{\sigma}^2}{2\hat{\kappa}}(1 - e^{-2\hat{\kappa}\Delta
  t}) \right) $$

A surge is recorded if $\exp(\bar{y} + x_{t+h}) \geq S_{\text{last}} \times (1 + \text{threshold})$ for any step $h$ within the forecast horizon.

It is important to note that the case of OU and GBM models are processed through Monte Carlo simulation, which produces error bounds.

\section{Additional SDE test on different markets}
\label{app:add_test}

To establish a conceptual foundation for comparative analysis, this section delineates the performance characteristics and general tendencies of four stochastic models—Ornstein-Uhlenbeck (OU), Geometric Brownian Motion (GBM), Jump-Diffusion (JD), and Generalized Jump-Diffusion (GJD) on the S\&P 500.

\begin{figure}
    \centering
    \includegraphics[width=\textwidth]{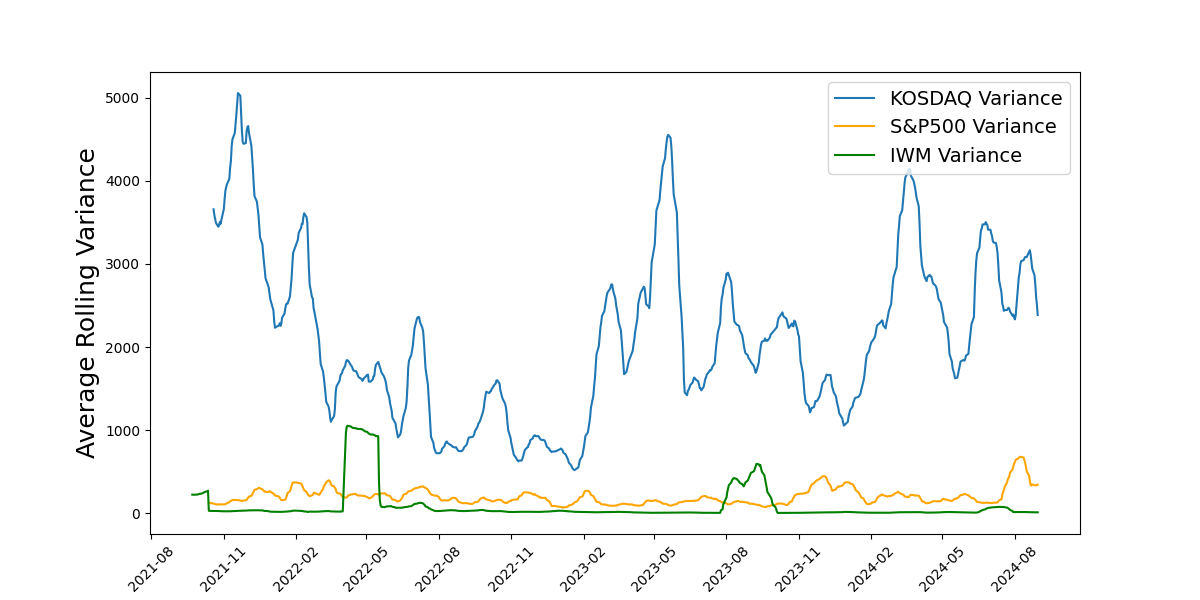}
    \caption{Average Rolling Variance of Prices}
    \label{fig:rolling_variance}
\end{figure}

The average rolling variance measures the variance of historical fluctuations computed over a moving time window using the closing prices of each respective market index, thereby capturing how underlying market volatility evolves over time. The average rolling variance for the examined markets for 30 days window is illustrated in \Cref{fig:rolling_variance}. As hypothesized, the KOSDAQ index exhibits the highest historical variance, followed by the IWM, while the S\&P 500 consistently maintains the lowest variance profile. This hierarchy provides a crucial rationale for the analysis presented in the following subsections. Specifically, the elevated variance in the KOSDAQ and IWM suggest a market environment with lower structural inertia, where price processes are more susceptible to the discrete discontinuities captured by JD. Conversely, the relatively lower variance levels of the S\&P 500 reflect a highly liquid, stable models are better analyzed by the OU, which follows mean values of prices.

\subsection{S\&P 500 Index}

We replicate this analysis for the S\&P 500 index in Table~\ref{tab:sp500_merged_full}.

\begin{table}[t]
\centering
\caption{Merged Performance Metrics for S\&P 500 (2016--2024)}
\label{tab:sp500_merged_full}
\begin{tabular}{lcccc}
\toprule\toprule
\textbf{Model} & \textbf{BA} & \textbf{Precision} & \textbf{Recall} & \textbf{AP} \\ \hline
OU & -- & $0.3738 \pm 0.0016$ & $0.1233 \pm 0.0004$ & 0.0543 \\
GBM & -- & $0.1445 \pm 0.0010$ & $0.1112 \pm 0.0008$ & 0.0202 \\ \hline
JD & 1.5 & 0.1581 & 0.1216 & 0.0253 \\
GJD & 1.5 & 0.1179 & 0.2067 & 0.0288 \\ \hline
JD & 2.0 & 0.1550 & 0.0600 & 0.0129 \\
GJD & 2.0 & 0.1462 & 0.0572 & 0.0105 \\ \hline
JD & 2.5 & 0.1173 & 0.0070 & 0.0012 \\
GJD & 2.5 & 0.1673 & 0.0075 & 0.0013 \\ \hline
JD & 3.0 & 0.0265 & 0.0001 & 0.0000 \\
GJD & 3.0 & 0.0636 & 0.0002 & 0.0000 \\
\bottomrule\bottomrule
\end{tabular}
\end{table}

The S\&P 500 results reveal a great difference compared to the KOSDAQ results. In particular, the S\&P 500 appears to be a more challenging environment for predictive precision; across the majority of tested frameworks, except for OU, overall precision scores were lower than those observed in the KOSDAQ. The OU process, which emerged as the dominant performer, achieves precision scores more than double those of any other model in this market.

The success of the OU process in the S\&P 500 can be attributed to the index's high level of market efficiency and the tendency of large-cap equities to oscillate around local equilibrium levels. While the KOSDAQ is driven by speculative volatility and frequent discontinuities, the S\&P 500 is characterized by mean-reverting price corrections. The mathematical structure of OU, which explicitly accounts for the rate of reversion to a long-term mean, effectively captures these "rebound" behaviors during the 20-day forecast horizon. Conversely, GBM performed comparatively poor in this context, yielding results comparable to JD and GJD. This suggests that the memoryless random walk assumption of GBM fails to account for the corrective oscillations that define mature, liquid indices during periods of stability.

A critical finding for JD and GJD in this market is the requirement for a higher BA to achieve competitive precision. In the S\&P 500, a higher $BA$ is necessary to filter out the high-frequency diffusive noise that the models might otherwise misinterpret as jumps. The consistently lower precision of JD and GJD—even with optimized $BA$—suggests a fundamental difference in jump dynamics. We hypothesize that the massive market capitalization and institutional liquidity of S\&P 500 act as a structural buffer, absorbing shocks that would have shown as jumps in smaller markets. This "dampening" effect results in a distribution where extreme events are rare and often do not conform to the exponential decay rates $(\eta_1, \eta_2)$ assumed by the Kou framework.

Ultimately, the results indicate that while the KOSDAQ is a "jump-heavy" environment where complexity (GJD) is rewarded, the S\&P 500 is a "mean-seeking" environment where parsimony and reversion-tracking (OU) are the keys to predictive precision. The lower overall performance of the other models suggests that the S\&P 500 may be characterized by "fat-tailed" noise that requires even more sophisticated stochastic volatility or tempered stable processes to encapsulate the dampened arrival rates of extreme events.

Ultimately, the relative performance of these models serves as a proxy for the underlying market structure: JD and GJD excel in capturing the jumps of speculative growth, while OU and GBM provide higher precision in stable, liquid regimes where the price process is governed by continuous dynamics rather than discrete shocks.

\subsection{OU and GBM on KOSDAQ and IWM}

We apply the analysis of OU and GBM on KOSDAQ and IWM in Table~\ref{tab:baseline_comparison_stacked}.

\begin{table}[t]
\centering
\caption{OU and GBM for KOSDAQ and IWM}
\label{tab:baseline_comparison_stacked}
\begin{tabular}{lccc}
\toprule\toprule
\textbf{Model} &  \textbf{Precision} & \textbf{Recall} & \textbf{AP} \\ \hline
\multicolumn{4}{c}{\textbf{KOSDAQ}} \\ \hline
OU & $0.2769 \pm 0.0007$ & $0.1081 \pm 0.0002$ & 0.1936 \\
GBM &  $0.2343 \pm 0.0004$ & $0.2049 \pm 0.0002$ & 0.2005 \\ \midrule\midrule
\multicolumn{4}{c}{\textbf{IWM}} \\ \hline
OU &  $0.2912 \pm 0.0006$ & $0.1695 \pm 0.0003$ & 0.0475 \\
GBM &  $0.2387 \pm 0.0002$ & $0.2086 \pm 0.0004$ & 0.0566 \\ 
\bottomrule\bottomrule
\end{tabular}
\end{table}

In terms of precision on the IWM dataset, the OU process yields the highest value compared to the JD and GJD frameworks, indicating that mean-reverting tendencies remain a dominant feature of small-cap price corrections over a 20-day horizon. Conversely, for the KOSDAQ dataset, while the OU process outperforms GBM, it fails to surpass the highest recorded precision baseline of 0.2852. Furthermore, the average precision (AP) values for both the OU and GBM models remain strictly below the peak AP achieved by the GJD framework across both the IWM and KOSDAQ datasets.

These results imply that while the OU process may serve as robust options for large-cap indices like the S\&P 500, it fails to yield competitive results for smaller-cap, higher-volatility markets such as KOSDAQ or IWM. Consequently, the assumption of mean reversion or pure diffusion appears to hold only under specific conditions or within highly structured asset classes, whereas the GJD framework provides the necessary flexibility to capture more dynamics in market.

\end{document}